\documentclass[twocolumn,9pt]{article}

\usepackage[square,numbers,sort&compress,comma]{natbib}

\usepackage{amsmath}
\usepackage{amssymb}
\usepackage{caption}
\usepackage{graphicx}
\usepackage{latexsym}
\usepackage{times}
\usepackage{float}
\usepackage{hyperref}
\usepackage[dvipsnames]{xcolor}

\usepackage{tikz}
\usetikzlibrary{positioning,calc,fit,shapes.geometric,arrows.meta}
\definecolor{boxcyan}{RGB}{204,255,255}
\definecolor{boxred}{RGB}{255,153,153}
\newcommand{\rateeqscale}{0.9}

\usepackage{chemformula}

\topmargin - 12pt
\renewenvironment{abstract}%
              {%
               \small%
               {\bfseries \abstractname}%
               \par%
               \vspace{10pt}%
              }%

\renewcommand\abstractname{Abstract}

\renewcommand{\section}%
              [1]%
              {%
               \bgroup%
               \flushleft%
               \small\bf%
               \refstepcounter{section}%
               \arabic{section}. #1%
               \par%
               \egroup%
              }%

\renewcommand{\subsection}%
              [1]%
              {%
               \bgroup%
               \flushleft%
               \small\em%
               \refstepcounter{subsection}%
               \arabic{section}.%
               \arabic{subsection}. #1%
               \par%
               \egroup%
              }%

\renewcommand{\subsubsection}%
              [1]%
              {%
               \bgroup%
               \flushleft%
               \small\em%
               \refstepcounter{subsubsection}%
               \arabic{section}.%
               \arabic{subsection}.%
               \arabic{subsubsection}. #1%
               \par%
               \egroup%
              }%

  \newcommand{\acknowledgement}%
              [1]%
              {%
               \bgroup%
               \flushleft%
               \small\bf%
               #1%
               \par%
               \egroup%
              }%

  \newcommand{\sectionbib}%
              [1]%
              {%
               \bgroup%
               \flushleft%
               \small\bf%
               #1%
               \par%
               \egroup%
              }%

\begin{document}

\small
\baselineskip 10pt

\setcounter{page}{1}
\title{\LARGE \bf A low-precision method for chemical kinetics of combustion simulations on GPUs}

\author{{\large Surya Neelakandan$^{a}$, Aswin Kumar Arumugam$^{a}$,}\\ {\large Manikandan Nishanth Muthukumaran$^{a}$, Surya Datta Sudhakar$^{a}$, {Subhajit Safui$^{b}$},}\\ {\large {Ramsatish Kaluri$^{b}$}, Konduri Aditya$^{a,*}$}\\[10pt]
        {\footnotesize \em $^a$Department of Computational and Data Sciences, Indian Institute of Science, Bengaluru, 560012, KA, India}\\[-5pt]
        {\footnotesize \em $^b$Siemens Corporate Technology, Bengaluru, 560100, KA, India}%
        }

\date{}

\twocolumn[\begin{@twocolumnfalse}
\maketitle
\rule{\textwidth}{0.5pt}
\vspace{-5pt}

\begin{abstract}

The cost of stiff chemical kinetics often limits reacting-flow simulations. We present a low-precision framework for chemical kinetics on graphics processing units (GPUs) that performs more than 80\% of the floating-point operations in half precision (FP16) and the rest in single precision (FP32). This reduces data movement and exploits the higher arithmetic throughput of FP16. However, thermochemical quantities span a dynamic range much wider than that of FP16, and its roughly three significant digits cannot resolve small changes in the chemical state. We therefore introduce a dynamic scaling strategy that rescales each species during time integration, keeping the scaled state within the FP16 range and consistent with the governing equations. An \textit{a priori} recipe further pairs operations and splits variables according to their bounds, so that FP16 arithmetic remains representable and accurate. For hydrogen, ethylene and \textit{n}-heptane mechanisms, the maximum deviations from FP64 solutions are 0.75\% in ignition delay time, 4.6~K in temperature and 0.9\% in species mass fractions. For \textit{n}-heptane on an NVIDIA A100 GPU, the low-precision solver is up to $2.13\times$ and $1.67\times$ faster than FP64 and FP32, respectively, because reduced data movement doubles the arithmetic intensity relative to FP64. As GPUs from exascale systems to edge devices increasingly favor FP16, this work enables accurate chemical kinetics on hardware where FP64 is expensive or unavailable.

\end{abstract}
\vspace{10pt}

{\bf Novelty and significance statement}

\vspace{10pt}
This work shows that stiff chemical kinetics, usually computed in FP64, can be integrated accurately with most of the arithmetic in half precision (FP16). To the authors' knowledge, this has not previously been demonstrated for combustion. The central idea is to make FP16 arithmetic representable by construction rather than by trial. Species are rescaled as the solution evolves, and the bounds of each variable determine in advance how operations are arranged. These principles are generalizable across mechanisms and time integrators. The significance follows from hardware trends. GPUs from exascale systems to edge devices increasingly favor FP16, and chemistry solvers limited by data movement benefit directly from narrower data types.

\vspace{5pt}
\parbox{1.0\textwidth}{\footnotesize {\em Keywords:} Numerical combustion; Chemical kinetics; Low-precision arithmetic; Dynamic scaling; GPU computing.}
\rule{\textwidth}{0.5pt}
*Corresponding author. \hspace{4 pt} \textit{E-mail address:} konduriadi@iisc.ac.in
\vspace{5pt}
\end{@twocolumnfalse}]

\section{Introduction\label{sec:introduction}}  \addvspace{10pt}

Massively parallel high-fidelity simulations of reacting flows are routinely used to study combustion dynamics in propulsion and power-generation engines \cite{Niemietz2023}. These simulations solve the governing partial differential equations (PDEs) for mass, momentum, energy and species, and spend a large share of the computation on the chemical kinetics and source terms \cite{Chen2011, Shi2012, Mira2023}.
Over the last decade, graphics processing units (GPUs) have been widely adopted to accelerate scientific software, including such PDE solvers \cite{Mira2023, Wilfong2026}. With thousands of lightweight cores in streaming multiprocessors and high-bandwidth memory, GPUs reach about an order of magnitude higher theoretical peak throughput than CPUs \cite{Shi2012, Vermeire2017}. GPUs now provide most of the compute at all scales, from exascale supercomputers for high-fidelity simulations to edge devices hosting interactive digital twins. Earlier GPU implementations of stiff chemical kinetics achieved large speed-ups with implicit and semi-implicit methods \cite{Shi2012, Sewerin2015} and matrix-based computations, using portable programming models such as Legion \cite{Treichler2017} and Kokkos \cite{Uranakara2023}, and frameworks based on adaptive mesh refinement \cite{Esclapez2023, Carreon2026}. These studies report higher arithmetic intensity, showing that GPUs can outperform CPUs at similar data-movement cost.

The recent adoption of artificial intelligence, in particular deep learning, on GPUs has increased the number of low-precision arithmetic units, which reduce the computational cost \cite{Higham2022}. Scientific computing has used these units in mixed-precision algorithms that solve large linear systems while keeping round-off errors acceptable \cite{Higham2022, Baboulin2009}. Flow solvers have applied mixed precision at different levels to reduce data movement and improve arithmetic intensity. Combinations of double (FP64) and single (FP32) precision were shown to be feasible for practical compressible turbulent flow simulations \cite{Karp2026, Wang2022}. In distributed simulations, other works computed in FP64 and communicated in FP32 or half precision (FP16) \cite{Rogowski2021}, or computed in FP32 and stored data in FP16 \cite{Wilfong2025}, and both reported a considerable increase in round-off error. Introducing FP32 into parts of a discontinuous Galerkin compressible flow solver gave a speed-up of up to $2.7\times$ on GPUs over a fully FP64 implementation, but the $L_2$ error stalled at about $10^{-3}$, degrading grid convergence \cite{Yeo2026}.

Despite these efforts in non-reacting flows, reacting-flow simulations are still performed mostly in FP64. In the literature, mixed precision usually refers to a combination of FP64 and FP32. In this work, all storage and arithmetic use FP16 and FP32 only, and we call this approach low precision to distinguish it from the FP64-FP32 approaches. Three challenges prevent a naive FP16 implementation: (i) overflow and underflow due to the wide dynamic range of thermochemical quantities that FP16 cannot accommodate, (ii) overflow and underflow of derived quantities computed from individually representable primitives, and (iii) round-off errors incurred in arithmetic operations with quantities of disparate magnitudes.

We therefore propose a dynamic scaling strategy that enables accurate low-precision chemical kinetics for fuel oxidation. We focus on chemical kinetics with skeletal mechanisms, because the chemistry often dominates the cost of reacting-flow simulations \cite{Niemeyer2014}. Many solvers separate chemistry and transport by operator splitting \cite{Strang1968, Niemeyer2014}. In the chemistry step, transport is frozen and each grid point or cell evolves as an independent \textit{homogeneous reactor} over one time step, so the homogeneous reactor studied here represents this step. The key contributions are: (i) a dynamic scaling strategy that enables accurate chemical kinetics evaluations in low precision, (ii) an \textit{a priori} recipe for scaling and splitting key variables and operations so that FP16 arithmetic is representable and accurate, (iii) a demonstration of accuracy for three fuels with distinct ignition chemistry (\ch{H2}, \ch{C2H4}, \textit{n}-\ch{C7H16}), and (iv) speed-ups over both FP64 and FP32 for the \textit{n}-\ch{C7H16} mechanism.

\section{Proposed low-precision methodology \label{sec:framework}} \addvspace{10pt}

\noindent
\emph{Governing equations and numerics.\label{subsec:governing_eqns}} The governing equations for an adiabatic, constant-volume, homogeneous ideal-gas reactor are
\begin{equation}
\scalebox{\rateeqscale}{$\displaystyle
\begin{aligned}
&\frac{d (\rho Y_k)}{dt} = \dot{\omega}_k W_k, \quad
\frac{d (\rho e)}{dt} = 0,\\
&e(T, Y_k) = \sum_{k=1}^{N_s} Y_{k}h_k(T, Y_k) - \frac{R_\mathrm{u}T}{W_{\text{mix}}(Y_k)}.
\end{aligned}$}
\label{eq:governing_equations}
\end{equation}
\vspace{-8 pt}
\begin{equation}
\scalebox{\rateeqscale}{$\displaystyle
\begin{aligned}
&\dot{\omega}_k \;=\; \sum_{j=1}^{N_r} \nu_{k j}\, \omega_j,~~~~
\nu_{k j} \;=\; \nu_{k j}^{\prime\prime}-\nu_{k j}^{\prime},\\
&{\omega}_j \;=\; A_j T^{b_j} \exp\left(\frac{-T_{\mathrm{a},j}}{T}\right) \prod_{k=1}^{N_s}\left(\frac{\rho Y_k}{W_k}\right)^{\nu_{kj}^{\prime}}.
\end{aligned}$}
\label{eq:rates}
\end{equation}
Here, $\rho$ and $e$ are the mixture density and specific internal energy, and $Y_k$, $W_k$, $\dot{\omega}_{k}$ and $h_k$ are the mass fraction, molecular weight, molar production rate and specific enthalpy of species $k$. In Eq.~\eqref{eq:rates}, $\dot{\omega}_{k}$ is the sum of the rates of progress $\omega_{j}$, weighted by the net stoichiometric coefficients $\nu_{kj}$, and $\omega_{j}$ follows the modified Arrhenius law. The temperature is obtained from $e$ by Newton's method. We integrate the species equations with the forward Euler and the second-order semi-implicit modified Patankar--Runge--Kutta (MPRK22) schemes \cite{Burchard2003, Kopecz2018}. The dynamic scaling does not depend on the time integrator.

\vspace{4 pt}

\begin{figure}[h!]
\centering
\includegraphics[width=5cm]{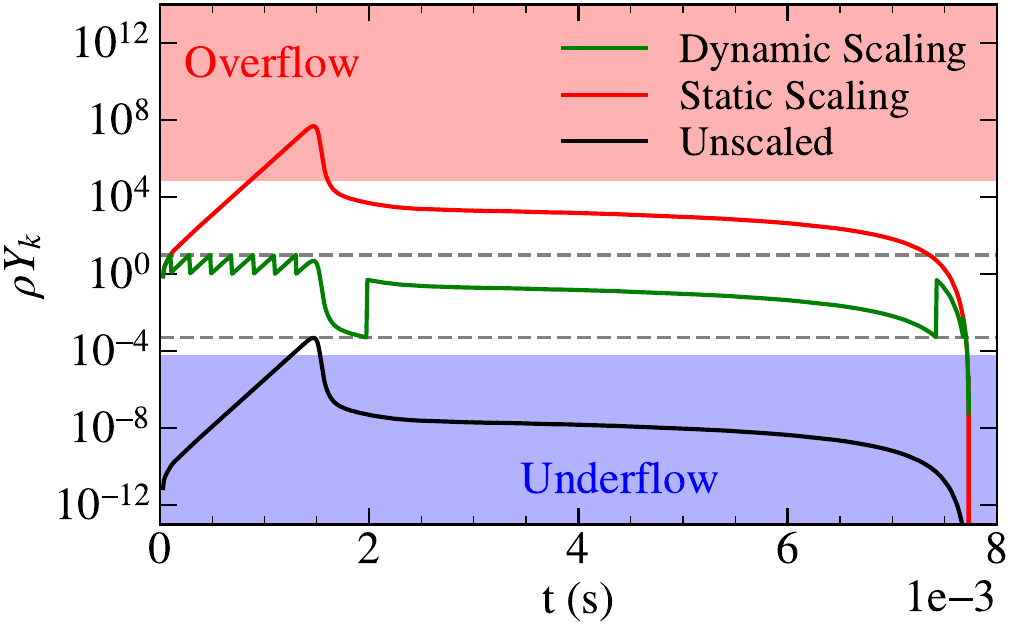}
\caption{\footnotesize Evolution of a representative $\rho Y_{k}$ demonstrating the static and dynamic scaling approaches.}
\label{fig:a_priori_scaling}
\end{figure}

\noindent\emph{Floating-point representation.\label{subsec:fp_intro}} Under the IEEE 754-2008 standard, used by most modern computers, FP16 represents normal magnitudes in $[6.1\times 10^{-5}, 6.5504\times 10^{4}]$ with about three significant decimal digits.
In Eqs.~\eqref{eq:governing_equations} and~\eqref{eq:rates}, the specific internal energy can exceed $10^{7}$~J/kg, whereas minor-species mass fractions fall well below $10^{-8}$.
Figure~\ref{fig:a_priori_scaling} shows the evolution of a representative mass fraction with the FP16 overflow and underflow limits. A value above the largest representable magnitude overflows to \texttt{inf}, which usually stops the simulation. A value below the smallest normal magnitude underflows. It first loses precision as a subnormal and then becomes zero, without warning, below the smallest subnormal magnitude. Derived quantities, such as rate constants and rates of progress, can also overflow or underflow even when their operands are representable. Operations on quantities of disparate magnitudes also incur large round-off errors at low precision. The dynamic scaling strategy below addresses these challenges.

\vspace{4 pt}

\noindent
\emph{Proposed dynamic scaling strategy.\label{subsec:scaling}}
A naive solution to the first challenge is to scale the participating variables once, at the initial state, so that they are representable in FP16. The scaling must also remain consistent with the governing equations. Such a static scaling allows the computation to proceed in low precision at first. However, a species changes by several orders of magnitude during ignition, and a fixed scale then leads to overflow or underflow, as shown in Fig.~\ref{fig:a_priori_scaling}. To address all three challenges systematically, we propose a dynamic scaling strategy together with an \textit{a priori} recipe for splitting and scaling the key quantities and operations.

Instead of a naive approach, we group the quantities and operations in the solver into four classes by how the three challenges affect them. Each class then receives its own combination of dynamic scaling, splitting and pairing. In the first class, scaling alone suffices, as neither round-off nor the results of operations limit the accuracy. The energy belongs to this class, since $\rho e$ remains constant and needs only the static scaling. In the second class, scaling is necessary but not sufficient, because round-off corrupts the small increments of the quantity. The term $\rho Y_k$ belong to this class. In the third class, the operands are representable, but the operations on them overflow or underflow, such as $T^{b_j}$ and $\exp(-T_{\mathrm{a},j}/T)$ in the rates of progress. In the fourth class, the operands are not representable in FP16, but the result of their operation is, as for the reference rate $\omega_{j,\text{ref}}$. The rest of this section treats the second, third and fourth classes in turn.
\begin{equation*}
\scalebox{\rateeqscale}{$\displaystyle
\begin{aligned}
&\rho \tilde{e} = \frac{\rho e}{c_{v,\text{ref}}T_{\text{ref}}}, \rho \tilde{Y}_k = \dfrac{\rho Y_k}{Y_{k, \text{ref}}},
&\frac{d (\rho \tilde{Y}_k)}{dt} = \frac{\dot{\omega}_k W_k}{Y_{k, \text{ref}}}.
\end{aligned}$}
\end{equation*}
Quantities in the second class span several orders of magnitude over time and change by small increments, so a fixed scale cannot represent them. We therefore scale each $\rho Y_k$ by a reference mass fraction $Y_{k,\text{ref}}$, an integer power of 10 that follows the evolution of the species. Each $Y_{k,\text{ref}}$ is constant within a time step, so the scaled equations remain consistent with Eq.~\eqref{eq:governing_equations}. After every time step, any $\rho\tilde{Y}_k$ outside the bounds of $5\times10^{-4}$ and $10$ is rescaled to $\mathcal{O}(1)$ by a new $Y_{k,\text{ref}}$, as shown in Fig.~\ref{fig:a_priori_scaling}. These bounds prevent overflow, but they do not reduce round-off. During the induction period, the increments of the mass fractions are of the order $10^{-8}$ or smaller, below the last significant digit of $\rho\tilde{Y}_k$. These increments carry the build-up of radicals, and losing them results in a shift in the ignition delay time. We therefore store each $\rho\tilde{Y}_k$ as a main part and an auxiliary part. The auxiliary part has its own reference of $10^{-3}\,Y_{k,\text{ref}}$, so the two parts together carry six to seven significant digits. The right-hand side increments only the auxiliary part. When the auxiliary part exceeds 10, it is added to the main part. The rounding error of this addition, computed exactly with the TwoSum algorithm~\cite{Knuth1997}, becomes the new auxiliary part. This compensated summation follows Kl\"ower et al.~\cite{Klower2022}.

Quantities in the third class are representable, but the operations on them are not. In the rates of progress, $T^{b_j}$ overflows in FP16 for the range of exponents $b_j$ found in the mechanisms used here, and $\exp(-T_{\mathrm{a},j}/T)$ overflows for negative and underflows for large positive activation temperatures. We therefore split each rate of progress in Eq.~\eqref{eq:rates} into a dimensionless part $\tilde{\omega}_j$ and a reference part $\omega_{j,\text{ref}}$, as in Eq.~\eqref{eq:rates_tilde}. In $\tilde{\omega}_j$, the temperature factors are never formed separately but evaluated as a single exponential. Two reference temperatures bound its argument, and both are fixed \textit{a priori}, from the mechanism data and the temperature range alone. The first, $T_{\mathrm{rb}} = 1500$~K, is common to all reactions and lies within the range of combustion temperatures, so $\ln(T/T_{\mathrm{rb}})$ remains of order one. The second, $T_{\mathrm{re},j}$, is set for each reaction from its activation temperature and temperature exponent, so that the argument remains within $(-3, 7]$ over the temperature range of the simulation. The exponential then lies between $0.05$ and $1.1\times10^{3}$, well inside the normal FP16 range. The factors of $\omega_{j,\text{ref}}$ are not representable in FP16 and belongs to the fourth class.
\begin{gather}
\scalebox{\rateeqscale}{$\displaystyle
\begin{aligned}
&\tilde{\omega}_j = \exp\!\left[b_j \ln\!\left(\dfrac{T}{T_{\mathrm{rb}}}\right) - \dfrac{T_{\mathrm{a},j}}{T} + \dfrac{T_{\mathrm{a},j}}{T_{\mathrm{re},j}}\right] \prod_{k=1}^{N_s}\left(\frac{\rho \tilde{Y}_k}{W_k}\right)^{\nu_{kj}^{\prime}},\\
&\omega_{j,\text{ref}} = A_j T_{\mathrm{rb}}^{b_j}
e^{\left(-\dfrac{T_{\mathrm{a},j}}{T_{\mathrm{re},j}}\right)}
\prod_{k=1}^{N_s}\left(Y_{k,\mathrm{ref}}\right)^{\nu_{kj}^{\prime}}.
\end{aligned}$}
\raisetag{1.6\baselineskip}
\label{eq:rates_tilde}
\end{gather}
The constant factors $A_j T_{\mathrm{rb}}^{b_j}$ and $\exp(-T_{\mathrm{a},j}/T_{\mathrm{re},j})$, together with the product of reference mass fractions, form $\omega_{j,\text{ref}}$, the main quantity of the fourth class. These factors span many decades, with $A_j$ above $10^{18}$ and the products of reference mass fractions below $10^{-15}$. We pair them so that the large and small factors of each reaction multiply before either is stored. Since the factors themselves lie outside the FP16 range, we compute this product in FP32 and store the result as an FP16 mantissa with an integer decimal exponent $q_j$. Since $\omega_{j,\text{ref}}$ depends on $Y_{k,\text{ref}}$, we recompute it only when a reference changes.

The bounds on $\rho\tilde{Y}_k$ are also fixed \textit{a priori}. The upper bound of 10 lies more than three orders of magnitude below the largest FP16 value. A species can therefore grow sharply within one time step, as it does during ignition, without overflow. The lower bound of $5\times10^{-4}$ lies just above the smallest normal value in FP16, so the two bounds span more than four orders of magnitude and rescaling remains infrequent. Species with $\rho Y_k$ below about $10^{-12}$~kg/m$^3$ are no longer rescaled and may underflow. At such small amounts, their contribution to the rates of progress and the heat release is negligible, so their underflow does not affect ignition.

\vspace{4 pt}

\begin{figure}[h!]
\centering
\resizebox{0.76\columnwidth}{!}{%
\begin{tikzpicture}[
    node distance=3.5mm,
    >={Stealth[length=2.2mm]},
    every node/.style={font=\normalsize},
    proc/.style={rectangle, rounded corners=2.5mm, draw, thick, fill=boxcyan,
                 minimum width=6.4cm, minimum height=0.75cm, align=center,
                 inner ysep=2pt},
    hot/.style={proc, fill=boxred},
    dec/.style={diamond, aspect=5.5, draw, thick, align=center, inner sep=0pt},
    line/.style={->, thick}
]
\node[proc] (init)
  {$t=0$: scale to obtain $(\rho\tilde{\mathbf{Y}},\rho\tilde{e})$};
\node[hot,  below=5.5mm of init] (solveT)
  {Solve for $T$ from $\rho\tilde{\mathbf{Y}}$, $\rho\tilde{e}$};
\node[proc, below=of solveT] (rhs)
  {Compute rates of progress $\omega_j$ \& RHS};
\node[proc, below=of rhs] (step)
  {Time step: $\rho\tilde{\mathbf{Y}}^{n}\rightarrow\rho\tilde{\mathbf{Y}}^{n+1}$};
\node[dec,  below=of step] (oob)
  {$\rho\tilde{\mathbf{Y}}$ out of bounds?};
\node[proc, below=5mm of oob] (rescale)
  {Rescale $\rho\tilde{\mathbf{Y}}$ and update $\mathbf{Y}_{\mathrm{ref}}$};
\node[hot,  below=of rescale] (omega)
  {Recompute $\omega_{\mathrm{ref}}$ from $\mathbf{Y}_{\mathrm{ref}}$};
\coordinate (rail) at ($(oob.east)+(1.3cm,0)$);
\draw[line] (init)  -- (solveT);
\draw[line] (solveT) -- (rhs);
\draw[line] (rhs)   -- (step);
\draw[line] (step)  -- (oob);
\draw[line] (oob.south) -- node[right]{Yes} (rescale.north);
\draw[line] (rescale) -- (omega);
\draw[thick] (oob.east) -- node[above]{No} (rail);
\draw[thick] (omega.east) -- (omega.east -| rail);
\draw[line] (omega.east -| rail) -- (solveT.east -| rail) -- (solveT.east);
\coordinate (bot) at ($(omega.south)+(0,2mm)$);
\node[draw, dashed, thick, fit=(solveT)(oob)(omega.north)(omega.east)(bot)(rail),
      inner xsep=4mm, inner ysep=3mm] (loop) {};
\node[rotate=90, anchor=north] at (loop.east) {Time loop};
\end{tikzpicture}}
\vspace{0.5 pt}
\caption{\footnotesize Flowchart of the dynamic scaling algorithm for chemical kinetics. The steps colored in cyan and red are performed in FP16 and FP32, respectively.}
\label{fig:low-prec-framework}
\end{figure}
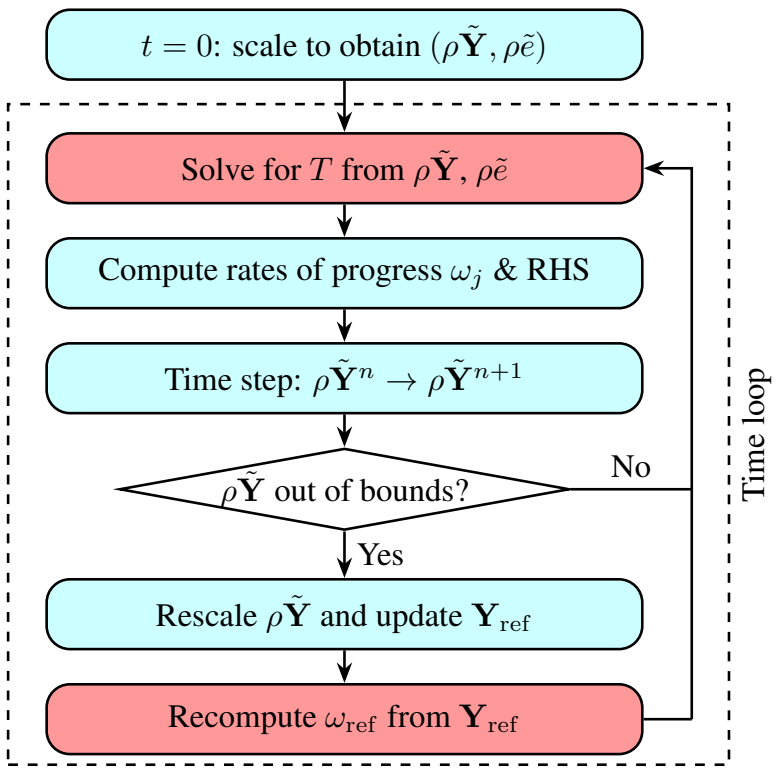

\noindent
\emph{Algorithm.\label{subsec:algo}} Figure~\ref{fig:low-prec-framework} summarizes the low-precision solver, where bold symbols denote vectors over all species. At $t=0$, the solver scales $\rho\mathbf{Y}$ and $\rho e$ by the initial references $\mathbf{Y}_{\mathrm{ref}}$ and $c_{v,\mathrm{ref}}T_{\mathrm{ref}}$, and computes $\omega_{j,\mathrm{ref}}$ for every reaction. Each reactor then carries its scaled state, the main and auxiliary parts of $\rho\tilde{\mathbf{Y}}$, the exponents of $\mathbf{Y}_{\mathrm{ref}}$, and the mantissas and exponents of $\omega_{j,\mathrm{ref}}$. Each time step proceeds in four stages. First, the temperature is obtained from the scaled state using Newton's method in FP32~\cite{Kelley2022}. Second, the rates of progress and the right-hand side are computed in FP16 using Eq.~\eqref{eq:rates_tilde}. Third, the time integrator advances $\rho\tilde{\mathbf{Y}}$, with the increments accumulated in the auxiliary parts and merged into the main parts when they exceed their bound. Fourth, any $\rho\tilde{Y}_k$ outside its bounds is rescaled, and its reference mass fraction is updated. The reference rates of the reactions involving a rescaled species are then recomputed in FP32. The temperature solve and this recomputation are the steps performed in FP32 in Fig.~\ref{fig:low-prec-framework}.

The algorithm extends to multidimensional reacting-flow solvers that use operator splitting~\cite{Strang1968}, where the chemistry step treats each cell as the homogeneous reactor described here. The \textit{a priori} quantities, namely the bounds, $T_{\mathrm{rb}}$ and $T_{\mathrm{re},j}$, depend only on the mechanism and the temperature range, so all cells share them. The dynamic quantities, $\mathbf{Y}_{\mathrm{ref}}$ and $\omega_{j,\mathrm{ref}}$, are stored per cell. Since the transport step changes the species between chemistry steps, each chemistry step begins with the same bounds check and rescaling used in the time loop. The chemistry of each cell requires no communication with its neighbors, so the parallel structure of the solver is unchanged.

\vspace{-6 pt}

\noindent
\emph{Implementation.\label{subsec:implement}}
The baseline and low-precision solvers share the following GPU implementation and optimizations. Both are written in C++ and CUDA for NVIDIA GPUs. Each thread advances one reactor, and one kernel launch advances all reactors by one time step. A batch of reactors with the same fuel and different initial conditions fills the GPU with enough active warps to hide memory latency. All reactors share one mechanism, whose data are read through the read-only data cache. Per-reactor state and work arrays reside in global memory, interleaved by reactor index so that the threads of a warp access consecutive addresses. Per-species temporaries reside in thread-private local memory.

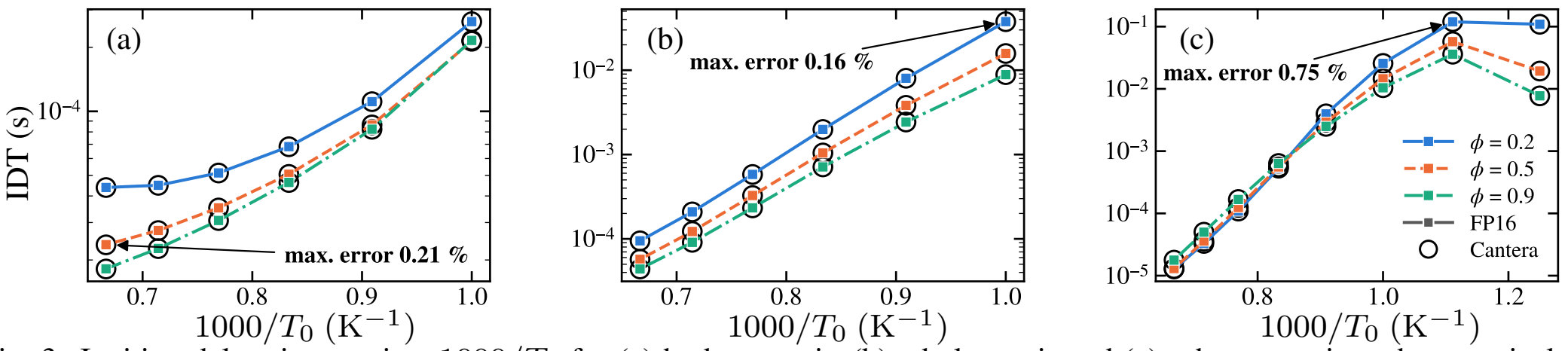
\begin{figure*}[t]
\centering
\includegraphics[width=4cm]{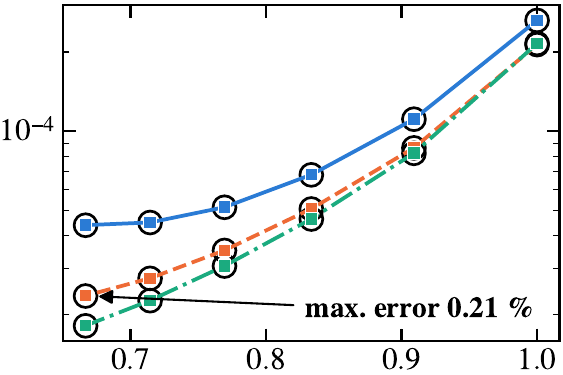}\hspace{0.6cm}
\includegraphics[width=4cm]{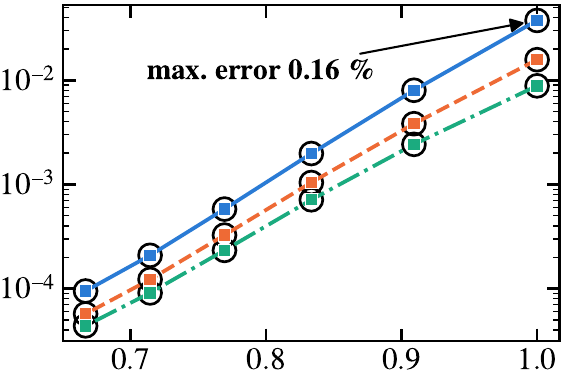}\hspace{0.6cm}
\includegraphics[width=4cm]{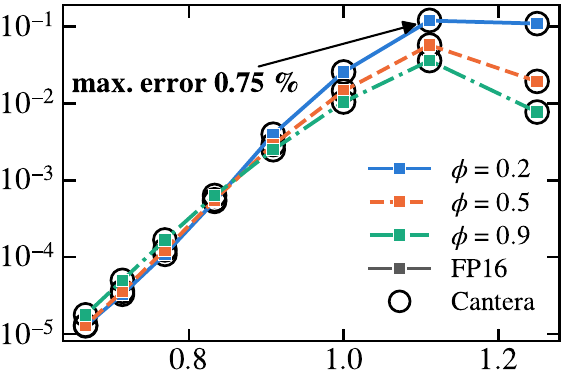}\hspace{-0.2cm}
\begin{picture}(0,0)
\put (-338,-7) {\footnotesize $1000/T_0~(\mathrm{K^{-1}})$}
\put (-205,-7) {\footnotesize $1000/T_0~(\mathrm{K^{-1}})$}
\put (-72,-7) {\footnotesize $1000/T_0~(\mathrm{K^{-1}})$}
\put (-385,27) {\footnotesize \rotatebox{90}{IDT (s)}}
\put (-360,65) {\footnotesize (a)}
\put (-225,65) {\footnotesize (b)}
\put (-92,65) {\footnotesize (c)}
\end{picture}
\vspace{0.3cm}
\caption{\footnotesize Ignition delay time against $1000/T_0$ for (a) hydrogen--air, (b) ethylene--air and (c) \textit{n}-heptane--air at three equivalence ratios. Lines with filled squares: FP16 framework. Open circles: \textsc{Cantera} (FP64). Annotations: maximum relative error.}
\label{fig:idt_plot}
\end{figure*}

The low-precision solver uses the same execution model, memory layout, and launch configuration as the baseline, and every optimization that does not depend on precision is applied to both solvers. We therefore attribute any difference in performance to the lower precision and the cost of dynamic scaling. The low-precision solver uses two floating-point types: the CUDA half-precision type $\verb|__half|$ and the single-precision type $\verb|float|$. Power-of-ten exponents and index arrays are stored as 16-bit integers ($\verb|int16_t|$) rather than $\verb|int|$, which halves the memory and memory traffic of these arrays. Two further choices are specific to the low-precision implementation. First, the matrices of the linear system are stored as $\verb|__half2|$, which packs the entries of two adjacent columns into one 32-bit word. A single instruction then updates both columns, which halves the instruction count of the elimination and substitution loops without changing the result, thereby exploiting the higher throughput of low precision. Second, reverse rate constants use a look-up table of species Gibbs free energies, computed in FP32 at start-up and stored as FP16 whole and fractional parts. The low-precision solver is measured to perform more than 80\% of its floating-point operations in FP16. The remaining FP32 operations come mainly from the nonlinear solve and the computation of reference rates.

\section{Results\label{sec:results}} \addvspace{10pt}
We evaluate the accuracy and performance of the low-precision framework for the oxidation of three fuels: hydrogen--air with 9 species and 21 reactions \cite{Li2004}, ethylene--air with 32 species and 206 reactions \cite{Luo2012}, and \textit{n}-heptane--air with 88 species and 387 reactions \cite{Yoo2011}. The initial conditions span equivalence ratios of 0.2--0.9, which cover lean to near-stoichiometric mixtures. The initial temperatures range over 1000--1500~K for hydrogen and ethylene at 1~atm, and over 800--1500~K for \textit{n}-heptane at 5~bar. We simulate \textit{n}-heptane at the higher pressure, as it makes the two-stage ignition and the NTC region more pronounced \cite{Ciezki1993, Curran1998}. All low-precision results use the dynamic scaling algorithm described in Sec.~\ref{sec:framework}. We integrate the \ch{H2} and \ch{C2H4} cases using the forward Euler scheme and MPRK22, respectively, both at a constant time step of $5$~ns. For \textit{n}-\ch{C7H16}, whose IDTs are much longer, we use MPRK22 with an adaptive time step between $2$~ns and $1$~$\mu$s to reduce the number of steps.

\vspace{4 pt}

\noindent
\emph{Accuracy.\label{subsec:accuracy}} The reference solutions are obtained using the ideal gas reactor software that is available in \textsc{Cantera} \cite{Goodwin2024}, which operates in double precision. Figure~\ref{fig:idt_plot} shows the ignition delay times (IDTs), characterized by maximum heat release rate, against initial temperature for all the initial conditions considered. The IDT plots for hydrogen and ethylene in Figs.~\ref{fig:idt_plot}(a) and (b) show a trend of decreasing IDT with increasing temperature and equivalence ratio. On the other hand, \textit{n}-heptane exhibits a negative temperature coefficient (NTC) at lower initial temperatures, where increasing temperature results in increased IDT, as shown in Fig.~\ref{fig:idt_plot}(c). The low-precision solver reproduces all three trends, with maximum relative IDT errors of $0.21\%$, $0.16\%$, and $0.75\%$ against \textsc{Cantera} for hydrogen, ethylene, and \textit{n}-heptane, respectively.

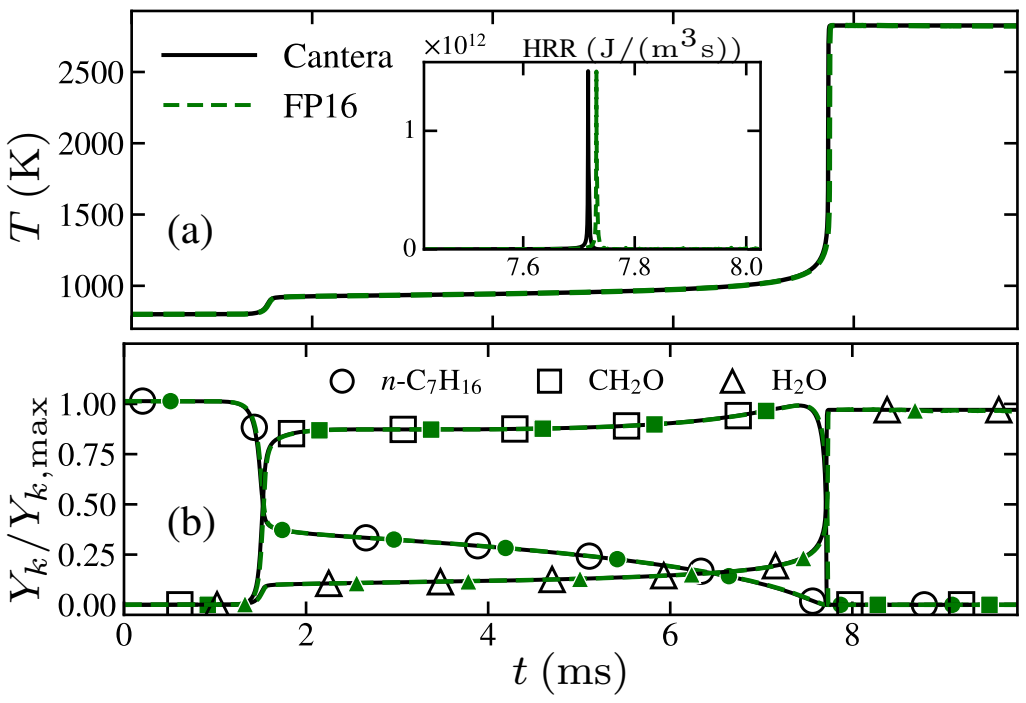
\begin{figure}[h!]
\centering
\hfill
\includegraphics[width=0.95\linewidth]{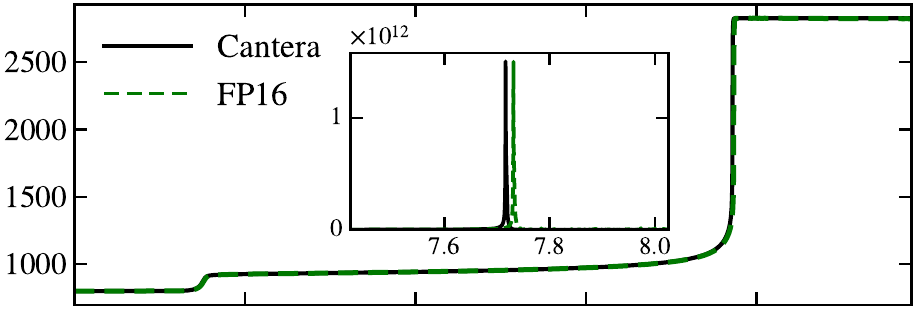}

\hfill
\includegraphics[width=0.95\linewidth]{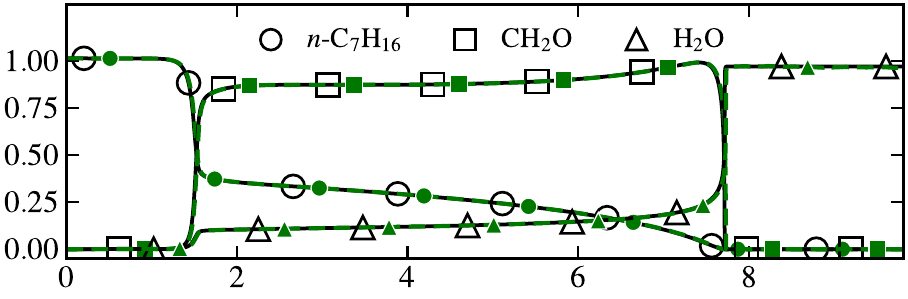}

\begin{picture}(0,0)
\put (0,7) {\footnotesize $t~\mathrm{(ms)}$}
\put (-65,90) {\footnotesize (a)}
\put (-65,35) {\footnotesize (b)}
\put (-95,90) {\footnotesize \rotatebox{90}{$T~\mathrm{(K)}$}}
\put (-95,22) {\footnotesize \rotatebox{90}{$Y_{k}/Y_{k,\mathrm{max}}$}}
\put (2,125) {\tiny HRR~$\mathrm{(J/(m^{3}s))}$}
\end{picture}
\caption{\footnotesize Two-stage \textit{n}-heptane--air autoignition at 800~K, 5~bar and $\phi = 0.9$: (a) temperature, with the heat release rate inset, and (b) normalized mass fractions. Black solid lines: \textsc{Cantera} (FP64). Green dashed lines: FP16 framework.}
\label{fig:nheptane_evolution}
\end{figure}

We further assess the accuracy of the low-precision solver on the two-stage autoignition of \textit{n}-heptane. Figure~\ref{fig:nheptane_evolution} shows the evolution of key thermochemical quantities from the two-stage ignition of the \textit{n}-heptane--air mixture at initial temperature and pressure of 800~K and 5~bar, respectively, and an equivalence ratio of $0.9$. As observed in Fig.~\ref{fig:nheptane_evolution}(a), the low-temperature chemistry raises the temperature by about 100~K at around 1.6~ms. The subsequent ignition, accompanied by maximum heat release, occurs at around 8~ms. Figure~\ref{fig:nheptane_evolution}(b) shows the mass fractions of key species reconstructed from the scaled variables. The first stage consumes part of the \textit{n}-\ch{C7H16} and forms \ch{CH2O} and \ch{H2O}. The second stage consumes the remaining fuel and the intermediate \ch{CH2O} and forms the major products. The low-precision framework matches the reference through both stages, with a maximum deviation of 4.6~K in temperature and 0.9\% in the peak species mass fractions across all the cases considered. Therefore, the low-precision framework reproduces both the ignition delay and the evolution of the thermochemical state across all fuels and conditions considered.

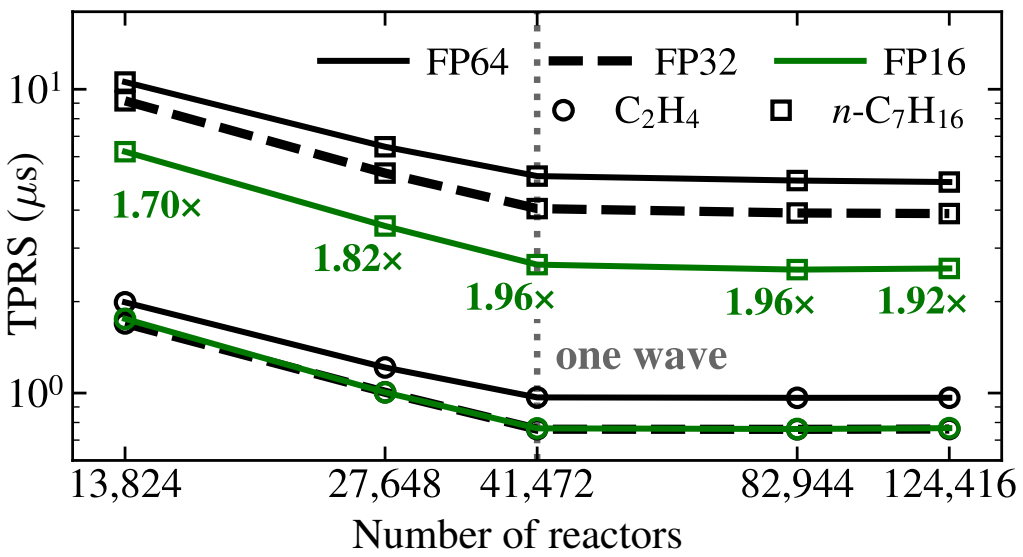
\begin{figure}[h!]
\centering
\includegraphics[width=\linewidth]{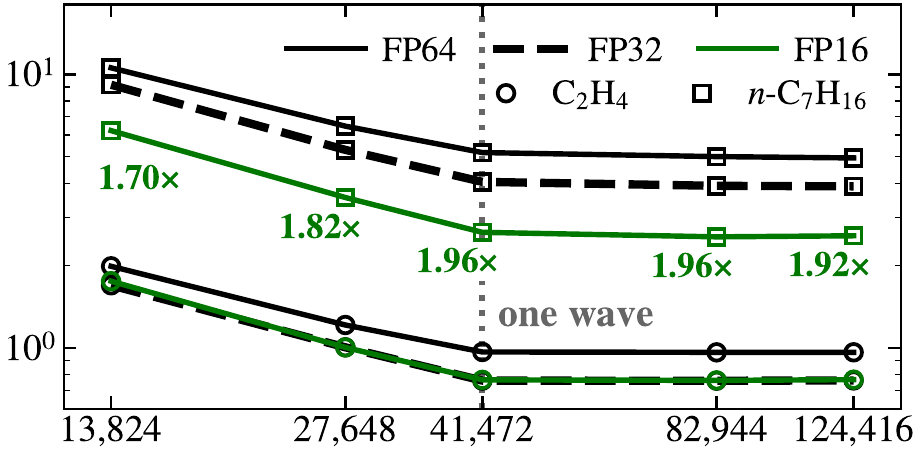}
\begin{picture}(0,0)
\put (-95,45) {\footnotesize \rotatebox{90}{TPRS ($\mu$s)}}
\put (-30,5) {\footnotesize Number of reactors}
\end{picture}
\caption{\footnotesize TPRS against number of reactors. Annotations: speed-up over FP64.}
\label{fig:reactor-sweep}
\end{figure}

\noindent
\emph{Performance.\label{subsec:Performance}} The performance of the low-precision solver is compared with the baseline solvers in FP64 and FP32. The solvers are built and executed using the GCC 11.5.0 host compiler and CUDA Toolkit 13.0 on an NVIDIA A100 80 GB PCIe GPU, which has 108 streaming multiprocessors (SMs).

Figure~\ref{fig:reactor-sweep} shows the time per reactor-step (TPRS) against the number of reactors for the baseline and low-precision solvers. TPRS is the wall time divided by the number of reactors and time steps. The ethylene and \textit{n}-heptane reactors start at 0.7~IDT, and the time is averaged over 1000 steps. TPRS decreases as the number of reactors increases, reaches its minimum at 41,472 reactors, and remains nearly constant beyond. On the A100, the register file of 65,536 32-bit registers per SM limits each of the 108 SMs to three resident blocks of 128 threads each. Only $108 \times 3 \times 128 = 41{,}472$ threads can run concurrently, and this set forms \textit{one wave}. A partial wave does not use all available threads to hide memory latency, so adding reactors reduces the TPRS. Beyond one wave, the additional reactors run in subsequent waves, so the total execution time grows with the number of reactors and TPRS remains constant. We therefore use one wave of reactors in all speed-up studies.

We measure the speed-up of the low-precision solver against the FP64 and FP32 baselines. For ethylene, MPRK22 advances with a constant time step, so we average the wall time per time step from 0 to 1.1~IDT. For \textit{n}-heptane, MPRK22 advances with an adaptive time step, and the activity of dynamic scaling varies during ignition. We therefore average over three windows of 500 steps each, starting at 0.7, 1.0 and 1.1~IDT. In a reacting-flow simulation, consecutive threads typically advance neighboring grid points, which hold similar thermochemical states. Threads within a warp therefore follow largely the same branches, whereas different warps advance different states and take different times to complete. To account for this load imbalance, we assign each warp one of 50 initial conditions, chosen at random from the ranges in Sec.~\ref{sec:results}.

\begin{figure}[h!]
\centering
\includegraphics[width=6cm]{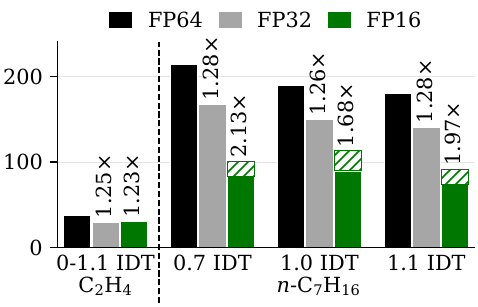}
\begin{picture}(0,0)
\put (-180,35) {\footnotesize \rotatebox{90}{TPTS (ms)}}
\end{picture}
\caption{\footnotesize Average wall time per time step (TPTS) for \ch{C2H4} and \textit{n}-\ch{C7H16}. Hatched bars: dynamic-scaling overhead. Annotations: speed-up over FP64.}
\label{fig:run-time}
\end{figure}
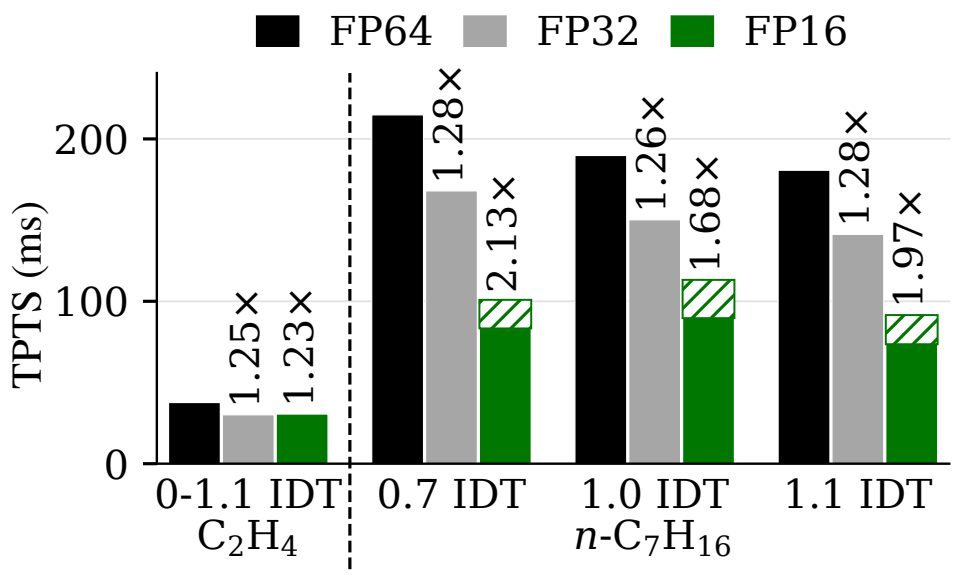

Figure~\ref{fig:run-time} shows the average wall time per time step of the three solvers. For ethylene, the FP32 and low-precision solvers are 1.25$\times$ and 1.23$\times$ faster than FP64, respectively. The low-precision solver is comparable to FP32 as the reactor state is small and the solver is less limited by data movement. For \textit{n}-heptane, the low-precision solver is 1.68--2.13$\times$ faster than FP64 and 1.33--1.67$\times$ faster than FP32, while the FP32 solver gains a nearly constant 1.26--1.28$\times$ over FP64. The speed-up of the low-precision solver varies with the cost of dynamic scaling, shown by the hatched bars. This cost is confined to ignition. At 1.0~IDT, the speed-up over FP64 reduces to 1.68$\times$, yet the solver remains the fastest of the three. After ignition, the cost of scaling relaxes and the speed-up recovers to 1.97$\times$.

\begin{table}[h!]
\footnotesize
\caption{Arithmetic intensity (FLOP/byte) of the solver kernel, \textit{n}-\ch{C7H16}, $5$~bar, $41{,}472$ reactors.}
\centerline{\begin{tabular}{lccc}
\hline
Window & FP64 & FP32 & FP16 \\
\hline
$0.7$ IDT & $0.237$ & $0.386$ & $0.549$ \\
$1.0$ IDT & $0.259$ & $0.420$ & $0.567$ \\
$1.1$ IDT & $0.270$ & $0.467$ & $0.556$ \\
\hline
\end{tabular}}
\label{tab:ai_dram}
\end{table}

Table~\ref{tab:ai_dram} relates these speed-ups to the arithmetic intensity, defined as the ratio of floating-point operations to bytes moved from DRAM. The FP64 solver reaches 0.24--0.27~FLOP/byte, far below the ridge point of about 5~FLOP/byte of the A100 in FP64, so this solver is memory-bound. The low-precision solver targets this bottleneck by storing and moving most of the state in FP16. This reduces the DRAM traffic by a factor of 5--9 and raises the arithmetic intensity to 0.55--0.57~FLOP/byte, 2.1--2.3 times that of FP64. This reduction in data movement drives its speed-up over FP64.
Since the arithmetic intensity remains well below the ridge point, further reductions in data movement can yield further speed-ups.

\section{Conclusions\label{sec:conclusions}} \addvspace{10pt}
A low-precision framework for chemical kinetics on GPUs was developed, with most of the arithmetic in FP16 and the rest in FP32. A dynamic scaling strategy confined each scaled species to the FP16 range by updating its reference mass fraction adaptively. An \textit{a priori} recipe of reference quantities, paired operations and split variables ensured that the factors of the rates of progress remained representable and computable in FP16. A main and an auxiliary part for each species recovered six to seven decimal digits and resolved the small increments of the induction period. The framework was assessed on hydrogen, ethylene and \textit{n}-heptane mechanisms of up to 88 species, integrated with the forward Euler and MPRK22 schemes at constant and adaptive time steps. It reproduced FP64 ignition delay times to within 0.75\% error and the two-stage ignition of \textit{n}-heptane to within 4.6~K deviation. On an NVIDIA A100 GPU, the low-precision solver was up to 2.13$\times$ faster than FP64 and 1.67$\times$ faster than FP32 for \textit{n}-heptane. Storing the state in FP16 doubled the arithmetic intensity relative to FP64, and the cost of dynamic scaling remained limited to the narrow ignition window. The advantage over FP32 increased from ethylene to \textit{n}-heptane with the size of the mechanism. Within an operator-splitting formulation, the chemistry step consists of independent reactors. The framework therefore extends at the cell level to multidimensional reacting-flow solvers, where we expect the speed-ups of the chemistry step to carry over. Since the framework uses no FP64, it also suits GPUs on edge devices with limited or no FP64 capability.

\acknowledgement{CRediT authorship contribution statement} \addvspace{10pt}

\textbf{SN, AKA}: conceptualization, methodology, software, formal analysis, investigation, writing (original draft).
\textbf{MNM, SDS}: methodology, software, validation, formal analysis, investigation, writing (original draft).
\textbf{SS, RK}: software, investigation.
\textbf{KA}: conceptualization, methodology, formal analysis, supervision, writing (review and editing).

\acknowledgement{Declaration of competing interest} \addvspace{10pt}

No competing interests.

\acknowledgement{Acknowledgments} \addvspace{10pt}

SN, AKA, MNM, and SDS: Siemens Fellowship. KA: ANRF Advanced Research Grant (2025/007790/ENS). NSM PARAM Rudra facility.

\footnotesize
\baselineskip 9pt

\clearpage
\thispagestyle{empty}
\bibliographystyle{proci}
\bibliography{refs}

\end{document}